\documentclass[nobibnotes, nofootinbib, aps, pra, twocolumn]{revtex4-2}
\usepackage{graphicx}
\usepackage{amssymb}
\usepackage{amsmath}
\usepackage{subcaption}
\usepackage{braket}
\usepackage{multirow}
\usepackage{tikz}
\usetikzlibrary{quotes, angles}
\usepackage{tikz-3dplot}
\usepackage{upgreek}

\usepackage{amsthm}
\theoremstyle{plain} 
\newtheorem{lemma}{Lemma}
\newtheorem{corollary}{Corollary}

\usepackage{hyperref}
\hypersetup{colorlinks=true,linkcolor=blue,filecolor=blue,citecolor=blue,urlcolor=cyan}

\begin{document}

\title{Robustness Under Stochastic Noise in Stern-Gerlach Interferometers Driven by an Inverted Harmonic Potential}

\author{Meng-Zhi Wu}
\email{mwu@spinq.cn}
% \affiliation{Van Swinderen Institute for Particle Physics and Gravity, University of Groningen, 9747 AG Groningen, the Netherlands}
% \affiliation{Independent Researcher, Shenzhen, China}
\affiliation{Shenzhen SpinQ Technology Co., Ltd., Shenzhen, China}

\author{Run Zhou}
\email{r\_zhou@hunnu.edu.cn}
\affiliation{Key Laboratory of Low-Dimensional Quantum Structures and Quantum Control of Ministry of Education, Key Laboratory for Matter Microstructure and Function of Hunan Province, Department of Physics and Synergetic Innovation Center for Quantum Effects and Applications, Hunan Normal University, Changsha 410081, China}
\affiliation{Hunan Research Center of the Basic Discipline for Quantum Effects and Quantum Technologies, Hunan Normal University, Changsha 410081, China}

\begin{abstract}
    Inverted harmonic potentials (IHPs) enable rapid generation of macroscopic spatial superpositions in Stern-Gerlach interferometers (SGIs), making noise robustness critical for experimental realization. Here, we analyze stochastic-noise-induced loss of the Ramsey spin witness in an IHP-driven SGI using exact Gaussian phase-space dynamics, linear-response transfer functions, and Green's-function perturbation theory. Separating bulk dephasing from endpoint mismatches via the Euler-Lagrange equation, we derive the acceleration transfer function $F_a(\omega)$ ($\propto\omega^{-4}$ at high frequencies) and evaluate the dephasing variance by residue calculus. Unlike harmonic-trap SGIs governed by real-frequency resonances at $S(\omega_0)$, IHP dephasing probes the analytically continued spectrum $S(i\nu_0)$ at imaginary-axis poles $\pm i\nu_0$ and grows exponentially with interrogation time. Furthermore, in the symmetric protocol, linear acceleration cancels identically in the endpoint separation ($\delta x_+ = \delta x_-$) with no contrast loss, whereas spin-dependent magnetic-gradient and quadratic curvature (e.g., gravity-gradient) noise produce zero dephasing ($F_\nu \equiv 0$) but degrade the overlap contrast through arm-antisymmetric Humpty-Dumpty deviations.
\end{abstract}

\maketitle

\section{Introduction}

Large-scale matter-wave interferometry provides a premier platform for precision inertial sensing~\cite{Cronin2009,Peters1999,Stray2022} and tests of fundamental gravitational physics, including the Einstein equivalence principle~\cite{PhysRevLett.125.191101}, long-baseline searches for gravitational waves~\cite{Abe_2021}, and gravitationally induced quantum entanglement~\cite{PhysRevLett.119.240401, PhysRevLett.119.240402}. Because the gravitational coupling constant $G$ is extremely small, detecting such signals requires mesoscopic test masses and long coherence times. For gravity-induced entanglement, typical parameter requirements are a mass $m\sim10^{-15}\,\mathrm{kg}$, a spatial separation $\Delta x\sim10\,\mu\mathrm{m}$, and a coherence time of $\sim0.1\,\mathrm{s}$~\cite{PhysRevLett.119.240401,PhysRevA.111.052207}.

A promising strategy for realizing mesoscopic interferometry is to use an inverted harmonic potential (IHP) to drive the test mass~\cite{Romero-Isart_2017,Pino_2018,PhysRevLett.132.023601}. This paradigm has been further developed through wide nonharmonic and pulsed optical-potential protocols~\cite{PhysRevLett.132.023601,Neumeier_2024}, with Wigner-function analyses describing the resulting nonlinear dynamics and decoherence~\cite{Riera-Campeny_2024}. Experimentally, the thermal motional state of a 125\,nm, 1.95\,fg nanoparticle has been expanded to 43.4\,nm in 260\,$\mu$s (760\,$\mu$s total) in an IHP~\cite{Tomassi_2026}, which remains two to three orders of magnitude below the requirements for gravity-induced entanglement.

In parallel, Stern-Gerlach interferometers (SGIs) employ spin-dependent magnetic forces to split and recombine the spatial trajectories of a massive particle, allowing the resulting spatial superposition to be read out through spin coherence~\cite{PhysRevLett.111.180403,SGI_experiment,Amit2019}. Recently, combining such spin-dependent forces with an IHP has been proposed to rapidly generate macroscopic superpositions on sub-second timescales~\cite{PhysRevA.111.052207}. This IHP-based SGI scheme has subsequently been extended to two-dimensional geometries incorporating realistic bias fields, gyroscopic stabilization, rotational dynamics, and spin-contrast analysis~\cite{Rizaldy:2026cln,Rizaldy:2026rot}. 

Coherence in such interferometers is limited by stochastic noise arising from mechanical vibrations, random inertial forces, and stray electromagnetic fields~\cite{PhysRevResearch.3.023178,PhysRevD.111.064004,PhysRevD.112.062006}. The visibility of the spin witness in an SGI is degraded by several mechanisms~\cite{Schlosshauer2004,9bzl-lfnq}, including path-phase dephasing, characterized by $\mathbb{E}[e^{i\delta\phi_{\rm diff}}]=e^{-\sigma_\phi^2/2}$; spatial decoherence, governed by $-\Lambda[\hat{x},[\hat{x},\hat{\rho}]]$~\cite{PhysRevA.84.052121}; and the Humpty-Dumpty problem~\cite{Englert1988}, wherein incomplete phase-space overlap of the recombined wave packets reduces the contrast $C=|\braket{\psi_1|\psi_2}|$~\cite{9bzl-lfnq,PhysRevD.112.062006}. 

For harmonic-trap SGIs, Wu~\cite{9bzl-lfnq} established a unified framework for analyzing these mechanisms. Within this framework, each mechanism is characterized by a decay factor whose exponent takes the form $\int S(\omega)F(\omega)\,d\omega$, where $S(\omega)$ is the noise power spectral density (PSD) and $F(\omega)$ is a mechanism-dependent transfer function~\cite{9bzl-lfnq, PhysRevResearch.3.023178, PhysRevD.107.104053}. When the test-mass trajectories are harmonic with intrinsic frequency $\omega_0$, the transfer functions are well approximated by delta functions centered at $\omega_0$, and the corresponding decay exponents become proportional to $S(\omega_0)$. This framework has been applied to inertial acceleration and torsion noise~\cite{PhysRevD.111.064004,PhysRevD.112.062006}, as well as magnetic noise~\cite{Moorthy:2025fnu,Moorthy:2026acc,Moorthy:2025bpz}.

Extending this framework to an IHP-based SGI introduces several distinct features and challenges. First, unlike in a harmonic trap, an initially Gaussian wave packet does not retain a fixed width during evolution; instead, it is exponentially squeezed by the time-evolution operator~\cite{Weedbrook2012,PhysRevA.111.052207}. Consequently, noise also alters the wave-packet overlap via the distorted trajectories relative to the evolving covariance, providing an additional channel for contrast loss. Second, the acceleration transfer function has no real-axis resonance; rather, its poles lie on the imaginary axis at $\pm i\nu_0$, requiring analytic continuation of the noise spectrum into the complex plane. As a result, the imaginary-axis pole at $i\nu_0$, via $S(i\nu_0)$, produces a contribution that grows exponentially with the interferometer duration, leading to rapid decay of the witness. This poses a major challenge for realizing IHP-based SGIs that has not, to our knowledge, been systematically addressed in the literature.

Motivated by this gap, we investigate the noise-induced witness loss and assess the robustness of IHP-based SGIs. Our main results are as follows:
\begin{itemize}
\item Using the exact Gaussian propagator and affine symplectic evolution, we determine the closed hyperbolic mean trajectories and the exponentially expanding covariance matrix $\Sigma(t)$, and formulate the spin-space Ramsey witness in terms of path-phase dephasing and phase-space contrast.
\item Applying the Euler-Lagrange equation, we isolate direct dephasing from endpoint mismatches, derive the closed-form acceleration transfer function $F_a(\omega)$ ($\propto\omega^{-4}$ at high frequencies), and evaluate general meromorphic PSDs via residue calculus, showing that the pole at $i\nu_0$ probes $S(i\nu_0)$. For the symmetric protocol, the quadratic transfer function vanishes identically, so quadratic curvature noise does not dephase the witness.
\item Solving the noisy equations of motion with the causal hyperbolic Green's function, we prove that linear acceleration noise cancels identically in the differential separation ($\delta x_+=\delta x_-$) with no Humpty-Dumpty loss, whereas spin-dependent magnetic-gradient noise and quadratic curvature noise generate arm-antisymmetric deviations that degrade the contrast.
\end{itemize}
The remainder of this paper is organized as follows. Section~\ref{sec:setup} presents the protocol and ideal witness; Sec.~\ref{sec:noise} introduces the noise model; Sec.~\ref{sec:path_dephasing} derives the dephasing variance; Secs.~\ref{sec:linear} and~\ref{sec:quadratic} analyze the contrast loss from linear and quadratic noise, respectively; and Sec.~\ref{sec:discussion} presents the discussion and conclusion. Technical derivations are collected in Appendices~\ref{appendix a} and~\ref{appendix b}.

\section{Dynamics of Ideal Interferometer}\label{sec:setup}

The spatial Hamiltonian of a Stern-Gerlach interferometer driven by an inverted harmonic potential can be written as~\cite{9bzl-lfnq,PhysRevA.111.052207,Rizaldy:2026cln,Moorthy:2025bpz,Romero-Isart_2017}
\begin{equation}
    \hat{H}_0 = \frac{\hat{p}^2}{2m} - \frac{1}{2}m\nu_0^2\hat{x}^2 + g\mu_B\eta\hat{S}_z\hat{x},
\end{equation}
where $g$ is the Land\'e $g$-factor, $\mu_B$ is the Bohr magneton, and $\eta\equiv\partial B/\partial x$ is the gradient of the magnetic field. 

For the spin degree of freedom, we assume that the test mass remains in the $s=\pm 1$ eigenstates without spin flips during the evolution. Accordingly, the spin state solely governs the splitting of the spatial trajectories, and the spatial Hamiltonian for each spin branch reduces to
\begin{equation}\label{pm Hamiltonian}
    \hat{H}_\pm = \frac{\hat{p}^2}{2m} - \frac{1}{2}m\nu_0^2\hat{x}^2 \pm g\mu_B\eta\hat{x},
\end{equation}
which describes two inverted harmonic oscillators subject to opposite spin-dependent linear potentials $\pm g\mu_B\eta\hat{x}$. 

Because these Hamiltonians do not produce bounded oscillatory motion, closing the interferometer requires multiple distinct stages---splitting, reflection, and recombination. A typical configuration comprises five stages---splitting, exponential expansion, reflection, exponential contraction, and recombination---which generally require additional harmonic and quartic potentials~\cite{PhysRevA.111.052207, Rizaldy:2026cln}.

In this work, we focus on the noise response of the exponential-inflation interferometer rather than the detailed implementation of these individual stages. Therefore, we adopt a simplified protocol in which reflection is achieved via an instantaneous pulse kick that reverses the momentum at time $T$, represented schematically by a delta function. The Hamiltonian then becomes
\begin{equation}
    \hat{H}_\pm = \frac{\hat{p}^2}{2m} - \frac{1}{2}m\nu_0^2\hat{x}^2 \pm g\mu_B\eta\hat{x} + \delta(t-T).
\end{equation}
For a quadratic Hamiltonian, the time evolution of a Gaussian state remains Gaussian~\cite{PhysRevA.111.052207}, as briefly demonstrated via the path-integral method in Appendix~\ref{appendix a}. Assuming the test mass is initially prepared in a Gaussian state, the time evolution of the branch with $s=\pm 1$ is described by the Wigner function~\cite{Wigner1932,Weedbrook2012}
\begin{multline}
    W_\pm(x,p) = \frac{1}{2\pi\sqrt{\det\Sigma}}\\
    \times\exp\left[-\frac{1}{2}\begin{pmatrix}
        x-\bar{x}_\pm \\
        p-\bar{p}_\pm
    \end{pmatrix}^T\Sigma^{-1}\begin{pmatrix}
        x-\bar{x}_\pm \\
        p-\bar{p}_\pm
    \end{pmatrix}\right],
\end{multline}
where $\bar{x}_\pm$ and $\bar{p}_\pm$ are the mean values of the position and momentum, and $\Sigma$ is the covariance matrix defined by
\begin{equation}
    \Sigma = \begin{pmatrix}
        \sigma^2_X & \sigma_{XP} \\
        \sigma_{XP} & \sigma^2_P
    \end{pmatrix}.
\end{equation}
For each arm of the interferometer, the mean values and the covariance matrix evolve according to the classical equation of motion and the Lyapunov equation~\cite{Weedbrook2012}
\begin{equation}\label{ideal EOM}
\begin{aligned}
    \frac{\mathrm{d}}{\mathrm{d}t}\begin{pmatrix}
        \bar{x}_\pm \\
        \bar{p}_\pm
    \end{pmatrix} &= J\begin{pmatrix}
        \bar{x}_\pm \\
        \bar{p}_\pm
    \end{pmatrix} + \begin{pmatrix}
        0 \\
        \mp g\mu_B\eta
    \end{pmatrix}, \\
    \frac{\mathrm{d}\Sigma}{\mathrm{d}t} &= J\Sigma + \Sigma J^T,
\end{aligned}
\end{equation}
for $0<t<T$ (with the mean momentum reversed by the pulse at $t=T$, while the spin-dependent driving term remains unchanged), where $J$ is the dynamical matrix given by
\begin{equation}
    J = \begin{pmatrix}
        0 & 1/m \\
        m\nu_0^2 & 0
    \end{pmatrix}.      
\end{equation}
For simplicity, we assume the initial conditions $\bar{x}_\pm(0) = \bar{p}_\pm(0) = 0$ and $\sigma_{XP}(0) = 0$. Solving for the mean values and covariance components in terms of hyperbolic functions yields, for $0<t<T$,
\begin{equation}\label{Evolution of Gaussian states}
\begin{aligned}
    \bar{x}_\pm(t) &= A_\pm(\cosh(\nu_0t)-1), \\
    \bar{p}_\pm(t) &= m\nu_0A_\pm\sinh(\nu_0t), \\
    \sigma^2_X(t) &= \sigma^2_X(0)\cosh^2(\nu_0t) + \frac{\sigma^2_P(0)}{m^2\nu_0^2}\sinh^2(\nu_0t),\\ 
    % + \frac{\sigma_{XP}(0)}{m\nu_0}\sinh(2\nu_0t), \\
    \sigma^2_P(t) &= m^2\nu_0^2\sigma^2_X(0)\sinh^2(\nu_0t) + \sigma^2_P(0)\cosh^2(\nu_0t), \\
    % + m\nu_0\sigma_{XP}(0)\sinh(2\nu_0t), \\
    \sigma_{XP}(t) &= \frac{1}{2}\left(m\nu_0\sigma^2_X(0) + \frac{\sigma^2_P(0)}{m\nu_0}\right)\sinh(2\nu_0t),
    % + \sigma_{XP}(0)\cosh(2\nu_0t) 
\end{aligned}
\end{equation}
where the characteristic amplitudes are $A_\pm \equiv \mp g\mu_B\eta/(m\nu_0^2)$.

For the return interval $T<t<2T$, the mean trajectory is obtained under the time-reversal replacement $t\to 2T-t$ in Eq.~\eqref{Evolution of Gaussian states}, so that the ideal classical paths over the full protocol are
\begin{equation}\label{ideal trajectories}
    x_\pm(t) = \left\{\begin{aligned}
        &A_\pm\big(\cosh(\nu_0t)-1\big),\quad &0<t<T, \\
        &A_\pm\big(\cosh[\nu_0(2T-t)]-1\big),\quad &T<t<2T.
    \end{aligned}\right.
\end{equation}
In contrast, because the pulse at $t=T$ affects only the mean momentum and leaves the dynamical matrix $J$ unchanged, the covariance matrix continues to expand exponentially according to Eq.~\eqref{Evolution of Gaussian states} throughout the full duration $0<t<2T$.

\subsubsection*{Spatial cat state}
Suppose the initial internal state is prepared in the superposition $\ket{S_z(0)} = (\ket{+}+\ket{-})/\sqrt{2}$. Driven by the state-dependent interaction, the spatial wave packet splits and evolves into a spatial cat state~\cite{PhysRevLett.111.180403,ArndtHornberger2014,Kovachy2015,Fein2019,Amit2019,SGI_experiment}. Taking the partial trace over the spin degree of freedom yields the reduced Wigner function of the test mass:
\begin{equation}
    W(x,p,t) = \frac{1}{2}\left(W_+(x,p,t) + W_-(x,p,t)\right) + W_{\rm int}(x,p,t),
\end{equation}
where the interference term $W_{\rm int}(x,p,t)$ takes the form
\begin{equation}\label{W_int definition}
    W_{\rm int}(x,p,t) = \frac{1}{2\pi\sqrt{\det\Sigma}}C(t)W_{\rm spa}(x,p,t)\cos\Phi(x,p,t).
\end{equation}
Here, $C(t)\in[0,1]$ serves as a global attenuation factor representing the contrast (or visibility) between the two wave packets, given for a pure Gaussian state by
\begin{equation}\label{contrast definition}
    C(t) = \exp\left[-\frac{1}{8}\begin{pmatrix}
        \Delta\bar{x} \\
        \Delta\bar{p}
    \end{pmatrix}^T\Sigma^{-1}\begin{pmatrix}
        \Delta\bar{x} \\
        \Delta\bar{p}
    \end{pmatrix}\right],   
\end{equation}
which generalizes the quantum overlap $|\braket{\psi_+|\psi_-}|$ between two pure Gaussian states, where $\Delta\bar{x}\equiv\bar{x}_+-\bar{x}_-$ and $\Delta\bar{p}\equiv\bar{p}_+-\bar{p}_-$. Notably, when the cross-covariance $\sigma_{XP}$ vanishes, Eq.~\eqref{contrast definition} simplifies to the familiar expression~\cite{Weedbrook2012}
\begin{equation}
    C = \exp\left(-\frac{(\Delta\bar{x})^2}{8\sigma^2_X} - \frac{(\Delta\bar{p})^2}{8\sigma^2_P}\right).
\end{equation}

The localized spatial envelope $W_{\rm spa}(x,p,t)$ acts as a phase-space Gaussian window, confining the quantum interference strictly within the central region between the two wave packets:
\begin{equation}
    W_{\rm spa}(x,p,t) = \exp\left[-\frac{1}{2}\begin{pmatrix}
        x-\bar{x}_c \\
        p-\bar{p}_c
    \end{pmatrix}^T\Sigma^{-1}\begin{pmatrix}
        x-\bar{x}_c \\
        p-\bar{p}_c
    \end{pmatrix}\right],
\end{equation}
where $\bar{x}_c = (\bar{x}_++\bar{x}_-)/2$ and $\bar{p}_c = (\bar{p}_++\bar{p}_-)/2$ define the central position in phase space between the two paths. 

The phase $\Phi(x,p,t)$ governs the fringe pattern in phase space. It consists of a differential path integral phase and an overlap phase
\begin{equation}
    \Phi(x,p,t) = \phi_{\rm path} + \phi_{\rm over}.
\end{equation}
The first term depends on the dynamical history of the quantum state, whereas the second is a boundary term determined solely by the initial and final states of the Gaussian wave packets. 

The phase $\phi_{\rm path}(t) \equiv \phi_+(t) - \phi_-(t)$ is the dynamical phase difference accumulated along the two paths, controlling the global shift of the fringes. These two path phases are given by the path integrals
\begin{equation}\label{ideal phase}
    \phi_\pm(t) = \frac{1}{\hbar}\int_0^t L_\pm[x_\pm(\tau), \dot{x}_\pm(\tau)]\,\mathrm{d}\tau,
\end{equation}
where the Lagrangians $L_\pm$ associated with the Hamiltonians Eq.~\eqref{pm Hamiltonian} read (for $0<t<T$, with opposite sign on the driving term for $T<t<2T$)
\begin{equation}
    L_\pm = \frac{1}{2}m\dot{x}_\pm^2 + \frac{1}{2}m\nu_0^2x_\pm^2 \mp g\mu_B\eta x_\pm.
\end{equation}
On the other hand, the overlap phase is 
\begin{equation}\label{overlap phase}
    \phi_{\rm over} = \frac{\Delta\bar{p}(x-\bar{x}_c) - \Delta\bar{x}(p-\bar{p}_c)}{\hbar},
\end{equation}
which generates high-frequency fringes perpendicular to the separation vector in phase space. Moreover, this phase equals the area of the triangle spanned by $(\Delta\bar{x}, \Delta\bar{p})$, $(x-\bar{x}_c, p-\bar{p}_c)$, and the origin in classical phase space~\cite{Schleich1988,Dowling1991}.

\begin{figure*}
    \centering
    \includegraphics[width=\textwidth]{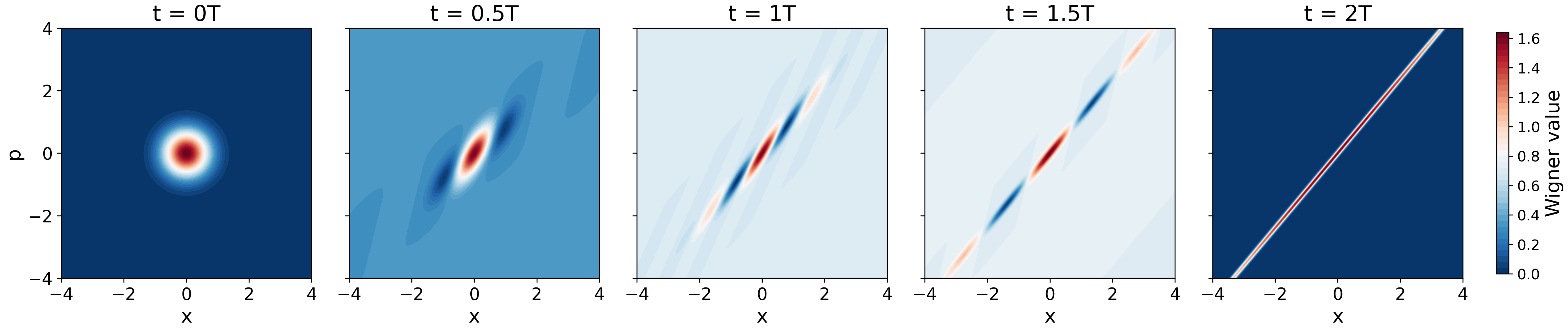}
    \caption{Wigner function of the spatial cat state at different times during the interferometric protocol.}
    \label{Wigner function}
\end{figure*}

At the final time $2T$, the mean values of the two wave packets return to the same point in phase space, i.e., $\bar{x}_+(2T)=\bar{x}_-(2T)$ and $\bar{p}_+(2T)=\bar{p}_-(2T)$, while the covariance matrix continues to expand exponentially. Consequently, the contrast $C(2T)$ reaches unity and the overlap phase $\phi_{\rm over}$ vanishes. Therefore, the interference term $W_{\rm int}(x,p,2T)$ is maximized at the center of phase space $(\bar{x}_c,\bar{p}_c)=(0,0)$, given by
\begin{multline}
    W_{\rm int}(x,p,2T) = \frac{\cos\phi_{\rm path}(2T)}{2\pi\sqrt{\det\Sigma}}\\
    \times\exp\left[-\frac{1}{2}\begin{pmatrix}
        x \\
        p
    \end{pmatrix}^T\Sigma^{-1}\begin{pmatrix}
        x \\
        p
    \end{pmatrix}\right].
\end{multline}
The Wigner function is shown in Fig.~\ref{Wigner function}.

\subsubsection*{Spin witness}
For a Stern-Gerlach interferometer, the witness is usually constructed in the spin space rather than from the spatial interference pattern. In the ideal case, the final state is separable between the spin and spatial degrees of freedom, so the spin witness can be used to measure the differential phase $\phi_{\rm path}(2T)$, which is typically implemented via Ramsey interferometry~\cite{Ramsey1949}. Specifically, one applies a $\pi/2$-pulse to the spin state and measures the final spin population. The expectation value of this witness is given by~\cite{PhysRevLett.111.180403, 9bzl-lfnq}
\begin{equation}
    \braket{W} \equiv P = \frac{1}{2}\left[1+\cos\phi_{\rm path}(2T)\right].
\end{equation}

\section{Dynamics of Noise}\label{sec:noise}

In a realistic experiment, the test mass is unavoidably affected by stochastic noise, which is usually modeled as a stationary Gaussian process with zero mean and a specified correlation function~\cite{9bzl-lfnq}. In particular, if $\xi(t)$ is a Gaussian process, any finite collection of samples $\{\xi(t_1), \xi(t_2), \ldots, \xi(t_n)\}$ follows a multivariate Gaussian distribution with zero mean, $\mathbb{E}[\xi(t)] = 0$ for all $t$, where $\mathbb{E}[\cdot]$ denotes the ensemble average. Wide-sense stationarity further requires that the autocorrelation function depends solely on the time difference, namely $\mathbb{E}[\xi(t)\xi(s)] = C(t-s)$ for some function $C$.

The \emph{power spectral density} (PSD) of a stochastic noise process $\xi(t)$ is defined as $S(\omega) \equiv \lim_{T \to \infty} \mathbb{E}\left[|\tilde{\xi}_T(\omega)|^2\right]/T$, where $\tilde{\xi}_T(\omega) = \int_{-T/2}^{T/2} \xi(t)\,\mathrm{e}^{-i\omega t}\,\mathrm{d}t$ is the Fourier transform of the noise over a finite interval $[-T/2, T/2]$. By the Wiener-Khinchin theorem~\cite{Gardiner2004}, the autocorrelation function and the PSD form a Fourier transform pair:
\begin{equation}
\begin{aligned}
    S(\omega) &= \int_{-\infty}^{\infty} \mathbb{E}[\xi(t)\xi(t+\tau)]\,\mathrm{e}^{-i\omega \tau}\,\mathrm{d}\tau, \\
    \mathbb{E}[\xi(t)\xi(t+\tau)] &= \frac{1}{2\pi}\int_{-\infty}^{\infty} S(\omega)\,\mathrm{e}^{i\omega \tau}\,\mathrm{d}\omega.
\end{aligned}
\end{equation}
Typical noise spectra include white noise, $1/f$ noise, and Lorentzian noise, whose PSDs are constant, inversely proportional to frequency, and single-peaked, respectively~\cite{Clerk2010}.

Noise $\xi(t)$ can couple to the test mass through linear ($\xi(t)\hat{x}$), spin-dependent ($\xi(t)\hat{x}\hat{S}_z$), or quadratic ($\xi(t)\hat{x}^2$) channels~\cite{9bzl-lfnq,PhysRevResearch.3.023178,Moorthy:2025bpz}. The linear coupling physically corresponds to a fluctuating acceleration acting on the test mass, for which we write $\xi(t)=m\delta a(t)$; the spin-dependent coupling corresponds to a fluctuating magnetic field gradient, $\xi(t)=g\mu_B\delta\eta(t)$; and the quadratic coupling corresponds to a fluctuating curvature of the inverted harmonic potential, $\xi(t)=m\delta\nu^2(t)$. Thus, these noise channels couple to the test mass via the perturbation Lagrangian
\begin{equation}\label{noise Lagrangian}
    \delta L = m\delta a(t) x + m\delta\nu^2(t)x^2 \mp g\mu_B\delta\eta(t)x,
\end{equation}
so that the classical equation of motion under linear and quadratic noise becomes (for $0<t<T$, with the mean momentum reversed by the pulse at $t=T$)
\begin{equation}\label{EOM under noise}
    \ddot{x}_\pm = \nu_0^2 x_\pm + \delta\nu^2(t)x_\pm + \delta a(t) \mp \frac{g\mu_B}{m}\big[\eta+\delta\eta(t)\big],
\end{equation}
where $\delta\nu^2(t)$ is defined from the corresponding fluctuation in the dynamical equation (or rescaled by a factor of $1/2$ relative to $\delta L$), and $\delta\eta(t)$ denotes the fluctuating part of the magnetic field gradient.

Under the influence of stochastic noise, the spin witness degrades via both dephasing and the Humpty-Dumpty problem~\cite{Englert1988}, reducing to~\cite{9bzl-lfnq}
\begin{equation}\label{witness}
    \braket{W} = \frac{1}{2}\left[1+\mathbb{E}[C]\mathrm{e}^{-\frac{\sigma_\phi^2}{2}}\cos\phi_{\rm path}(2T)\right].
\end{equation}

\section{Dephasing of Path Phases Induced by Noise}\label{sec:path_dephasing}

The ideal path phases in Eq.~\eqref{ideal phase} acquire stochastic corrections,
\begin{equation}\label{general fluctuated phase}
\begin{split}
    \phi_\pm(t) + \delta\phi_\pm(t) = \frac{1}{\hbar}\int_0^t &\big[L_\pm[x_\pm(\tau)+\delta x_\pm(\tau),\\
        &\dot{x}_\pm(\tau)+\delta\dot{x}_\pm(\tau)]\\
        &+ \delta L[x_\pm(\tau), \dot{x}_\pm(\tau)]\big]\,\mathrm{d}\tau.
\end{split}
\end{equation}
To leading order, the first term can be expanded as
\begin{equation}
\begin{split}
    L_\pm[x_\pm+\delta x_\pm, \dot{x}_\pm+\delta\dot{x}_\pm] &= L_\pm[x_\pm, \dot{x}_\pm] \\
        +& \frac{\partial L_\pm}{\partial x_\pm}\delta x_\pm + \frac{\partial L_\pm}{\partial \dot{x}_\pm}\delta\dot{x}_\pm.
\end{split}
\end{equation}
The zeroth-order term gives the ideal phase $\phi_\pm$. Using the Euler-Lagrange equation, $\partial L_\pm/\partial x_\pm=\mathrm{d}(\partial L_\pm/\partial\dot{x}_\pm)/\mathrm{d}\tau$, the remaining terms combine into a boundary contribution,
\begin{equation}
    \frac{\partial L_\pm}{\partial x_\pm}\delta x_\pm + \frac{\partial L_\pm}{\partial \dot{x}_\pm}\delta\dot{x}_\pm = \frac{\mathrm{d}}{\mathrm{d}\tau}\left(\frac{\partial L_\pm}{\partial\dot{x}_\pm}\delta x_\pm\right).
\end{equation}

For the dephasing calculation, we retain the direct action of the noise along the ideal trajectories. The endpoint contribution is associated with trajectory mismatch and is treated separately through the contrast. The resulting phase correction is
\begin{equation}
    \delta\phi_\pm(t) = \frac{1}{\hbar}\int_0^t \left[m\delta a(\tau)x_\pm(\tau) + m\delta\nu^2(\tau)x_\pm^2(\tau)\right]\mathrm{d}\tau.
\end{equation}
The spin-dependent gradient coupling $\mp g\mu_B\delta\eta(t)x$ does not contribute to this expression for the symmetric trajectories considered here, because its differential contribution is proportional to $x_+(\tau)+x_-(\tau)=0$; its effect on the contrast is analyzed in Sec.~\ref{sec:linear}.
The differential phase consequently fluctuates by
\begin{equation}
    \delta\phi_{\rm diff}(t) = \frac{m}{\hbar}\int_0^t\left[\delta a(\tau)\Delta x(\tau)+\delta\nu^2(\tau)\Delta x^2(\tau)\right]\mathrm{d}\tau,
\end{equation} 
where $\Delta x(t)\equiv x_+(t)-x_-(t)$ and $\Delta x^2(t)\equiv x_+^2(t)-x_-^2(t)$.

Because $\delta a(t)$ and $\delta\nu^2(t)$ are independent, stationary, zero-mean Gaussian processes, $\delta\phi_{\rm diff}(t)$ is also a zero-mean Gaussian random variable (although $\delta\phi_{\rm diff}(t)$ is no longer stationary). Its variance separates into two contributions,
\begin{equation}
    \sigma_\phi^2(t) = \sigma_a^2(t) + \sigma_\nu^2(t),
\end{equation}
where
\begin{equation}
\begin{aligned}
    \sigma_a^2(t) &= \frac{m^2}{\hbar^2}\int_0^t\int_0^t\mathbb{E}[\delta a(t_1)\delta a(t_2)]\Delta x(t_1)\Delta x(t_2)\,\mathrm{d}t_1\mathrm{d}t_2, \\
    \sigma_\nu^2(t) &= \frac{m^2}{\hbar^2}\int_0^t\int_0^t\mathbb{E}[\delta\nu^2(t_1)\delta\nu^2(t_2)]\\
    &\qquad\times\Delta x^2(t_1)\Delta x^2(t_2)\,\mathrm{d}t_1\mathrm{d}t_2.
\end{aligned}
\end{equation}
For the symmetric protocol \(x_+(t)=-x_-(t)\), one has \(\Delta x^2(t)=x_+^2(t)-x_-^2(t)=0\). Consequently, \(\sigma_\nu^2(t)\equiv0\): the quadratic curvature noise does not contribute to the dephasing. The general expression is retained in Appendix~\ref{appendix b} for unequal arm amplitudes, while in the symmetric protocol the quadratic noise affects the witness only through the contrast, as analyzed in Sec.~\ref{sec:quadratic}.
According to the Wiener-Khinchin theorem~\cite{Gardiner2004}, the autocorrelation functions can be written in terms of their PSDs, which gives
\begin{equation}\label{linear response sigma}
    \sigma_\phi^2(t) = \frac{m^2}{2\pi\hbar^2}\int_{-\infty}^{+\infty}\left[S_{aa}(\omega)F_a(\omega; t) + S_{\nu\nu}(\omega)F_\nu(\omega; t)\right]\mathrm{d}\omega,
\end{equation}
where $F_a(\omega; t)$ and $F_\nu(\omega; t)$ are given by
\begin{equation}\label{transfer functions definition}
\begin{aligned}
    F_a(\omega; t) &= \int_0^t\int_0^t\Delta x(t_1)\Delta x(t_2)\mathrm{e}^{-i\omega(t_1-t_2)}\,\mathrm{d}t_1\mathrm{d}t_2 \\
        &= \left|\int_0^t\Delta x(\tau)\mathrm{e}^{-i\omega\tau}\,\mathrm{d}\tau\right|^2, \\
    F_\nu(\omega; t) &= \int_0^t\int_0^t \Delta x^2(t_1)\Delta x^2(t_2)\mathrm{e}^{-i\omega(t_1-t_2)}\,\mathrm{d}t_1\mathrm{d}t_2 \\ 
        &= \left|\int_0^t \Delta x^2(\tau)\mathrm{e}^{-i\omega\tau}\,\mathrm{d}\tau\right|^2.
\end{aligned}
\end{equation}
Thus, the relationship between the phase fluctuation and the stochastic noise is a linear response, with $F_a$ and $F_\nu$ acting as \emph{transfer functions} (or \emph{filter functions})~\cite{Degen2017}. For the symmetric protocol, $F_\nu\equiv0$ as noted above. In the following, $F_a(\omega)\equiv F_a(\omega;2T)$ denotes its value for the complete protocol; the general quadratic transfer function is discussed in Appendix~\ref{appendix b}.

For the ideal trajectories given by Eq.~\eqref{ideal trajectories}, the linear transfer function is given by
\begin{equation}\label{transfer functions}
    F_a(\omega) = 4(\Delta A)^2\nu_0^2\frac{(\nu_0\sin(\omega T)-\omega\sinh(\nu_0T))^2}{\omega^2(\omega^2+\nu_0^2)^2},
\end{equation}
where $\Delta A\equiv A_+-A_-$.
\begin{figure}[!t]
    \centering
    \includegraphics[width=\columnwidth]{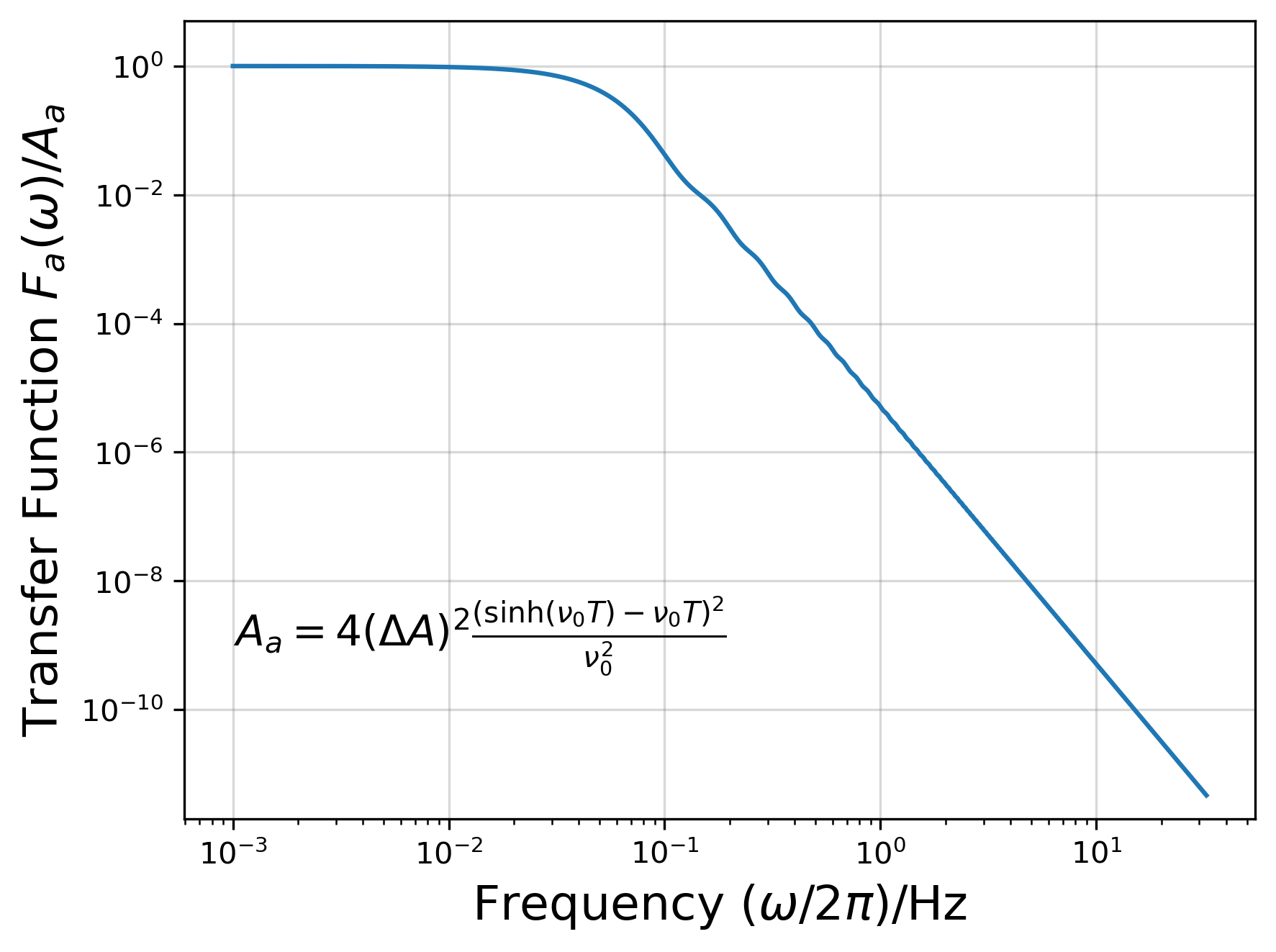}
    \caption{The linear transfer function $F_a(\omega)$ as a function of $\omega$ for the ideal trajectories given by Eq.~\eqref{ideal trajectories}. The parameters are chosen as $\nu_0=0.2$\,Hz and $T=10$\,s. The general quadratic transfer function is discussed in Appendix~\ref{appendix b}; it vanishes for the symmetric protocol.}
    \label{fig:transfer functions}
\end{figure}
As shown in Fig.~\ref{fig:transfer functions}, the transfer function decays as $\omega^{-4}$ in the high-frequency limit. In the low-frequency limit, it approaches the constant
\begin{equation}
    F_a(\omega) \to A_a = 4(\Delta A)^2\frac{(\sinh{\nu_0T}-\nu_0T)^2}{\nu_0^2}.
\end{equation}

Substituting $F_a$ into Eq.~\eqref{linear response sigma} yields integrals that can be evaluated by the residue theorem. As derived in Appendix~\ref{appendix b}, the linear-noise contribution is
\begin{equation}\label{sigma_a}
\begin{split}
    \sigma_{a}^2 =& \frac{m^2T(\Delta A)^2}{\hbar^2}\left(S_{aa}(i\nu_0)+2S_{aa}(0)\right) \\
        &+ \frac{m^2\nu_0(\Delta A)^2}{2\hbar^2}\sinh(2\nu_0T)\frac{\mathrm{d}}{\mathrm{d}\omega}\left(\frac{S_{aa}(\omega)}{\omega}\right)\bigg|_{\omega=i\nu_0} \\
        &- \frac{4m^2(\Delta A)^2}{\hbar^2\nu_0}\sinh(\nu_0T)S_{aa}(0).
\end{split}
\end{equation}
Since $F_\nu\equiv0$ for the symmetric protocol, the quadratic-noise variance vanishes and the dephasing is determined entirely by the linear-noise contribution above. As shown in Appendix~\ref{appendix b}, the poles of $S_{aa}(\omega)$ do not contribute to $\sigma_a^2$ by Lemma~\ref{lemma 3}; the result is determined solely by the poles at $\omega=i\nu_0$ and $\omega=0$. This expression therefore quantifies the dephasing contribution to the witness loss for meromorphic PSDs within the analytic assumptions specified in Appendix~\ref{appendix b}.

\section{Witness Loss Induced by Linear Noise}\label{sec:linear}

In this section, we focus on the linear couplings $m\delta a(t)\hat{x}$ and $\pm g\mu_B\delta\eta(t)\hat{x}$, which physically correspond to a fluctuating acceleration force and a fluctuating magnetic field gradient acting on the test mass, respectively~\cite{9bzl-lfnq,Moorthy:2025bpz}. The interaction Hamiltonian for linear acceleration noise is given by
\begin{equation}
    \hat{H}_{a} = -m\delta a(t)\hat{x}.
\end{equation}

\subsection{Fluctuation of Trajectories and Overlap Phase}

Under the linear noise $\delta a(t)$, the classical equation of motion becomes
\begin{equation}
    \ddot{x}_\pm = \nu_0^2 x_\pm + \delta a(t) \mp \frac{g\mu_B\eta}{m}, \qquad 0<t<T,
\end{equation}
with the mean momentum reversed by the pulse at $t=T$ while the spin-dependent driving term remains unchanged during the return interval. This inhomogeneous equation can be solved by the Green's function method, yielding the trajectory fluctuation
\begin{equation}
    \delta x_\pm(t) = \frac{1}{\nu_0}\int_0^t \sinh\!\big[\nu_0(t-\tau)\big]\delta a(\tau)\,\mathrm{d}\tau.
\end{equation}
Notably, both arms experience the same displacement fluctuation, $\delta x_+(t) = \delta x_-(t)$. Consequently, the two paths continue to overlap at the final time ($\Delta\bar{x}=\Delta\bar{p}=0$), and linear acceleration noise does not induce contrast loss in the spin witness~\cite{9bzl-lfnq}.

\subsection{Spin-Dependent Gradient Noise}

We now consider the spin-dependent coupling $\mp g\mu_B\delta\eta(t)\hat{x}$, which corresponds to a fluctuating magnetic field gradient. The perturbation of the equation of motion reads
\begin{equation}
    \delta\ddot{x}_\pm = \nu_0^2\delta x_\pm \mp \frac{g\mu_B}{m}\delta\eta(t).
\end{equation}
With the same initial conditions as above, the Green's function solution is
\begin{equation}
    \delta x_\pm(t)=\mp\frac{g\mu_B}{m\nu_0}\int_0^t\sinh\!\big[\nu_0(t-\tau)\big]\delta\eta(\tau)\,\mathrm{d}\tau.
\end{equation}
In contrast to the acceleration channel, the two arms are displaced in opposite directions, $\delta x_+(t)=-\delta x_-(t)$, so the noise does not cancel at the level of the differential phase-space separation. At the final time,
\begin{equation}
\begin{aligned}
    \Delta x(2T)&=-\frac{2g\mu_B}{m\nu_0}\int_0^{2T}\sinh\!\big[\nu_0(2T-\tau)\big]\delta\eta(\tau)\,\mathrm{d}\tau,\\
    \Delta p(2T)&=-2g\mu_B\int_0^{2T}\cosh\!\big[\nu_0(2T-\tau)\big]\delta\eta(\tau)\,\mathrm{d}\tau.
\end{aligned}
\end{equation}
Substituting these expressions into Eq.~\eqref{contrast definition} gives
\begin{equation}
\begin{aligned}
    C(2T) &= \exp\bigg\{-\frac{1}{8\det\Sigma(2T)}\bigg[ \sigma_P^2(2T)\big(\Delta x(2T)\big)^2 \\ 
        +& \sigma_X^2(2T)\big(\Delta p(2T)\big)^2 - 2\sigma_{XP}(2T)\Delta x(2T)\Delta p(2T)\bigg]\bigg\}.
\end{aligned}
\end{equation}
It is instructive to compare this result with the acceleration channel. The direct path-phase correction from the gradient noise is
\begin{equation}
    \delta\phi_{\rm diff}(2T)=-\frac{g\mu_B}{\hbar}\int_0^{2T}\delta\eta(\tau)\big[x_+(\tau)+x_-(\tau)\big]\,\mathrm{d}\tau,
\end{equation}
which vanishes identically because $x_+(\tau)=-x_-(\tau)$ for the symmetric protocol. Consequently, the spin-dependent gradient noise affects the witness solely through the Humpty-Dumpty (contrast) channel. This mirrors the result for harmonic SGIs, where magnetic-gradient noise likewise affects the spin witness through contrast loss rather than dephasing~\cite{9bzl-lfnq}.

Since $\delta\eta(t)$ is Gaussian, the contrast in Eq.~\eqref{contrast definition} must be averaged over the noise ensemble when evaluating the witness in Eq.~\eqref{witness}. For weak noise,
\begin{multline}
    \mathbb{E}[C]\simeq 1-\frac{1}{8\det\Sigma(2T)}\mathbb{E}\Big[\sigma_P^2(2T)\Delta x^2(2T)\\
    +\sigma_X^2(2T)\Delta p^2(2T)-2\sigma_{XP}(2T)\Delta x(2T)\Delta p(2T)\Big].
\end{multline}

\section{Witness Loss Induced by Quadratic Noise}\label{sec:quadratic}

Because time-dependent quadratic noise generally does not admit a closed-form analytical solution, we employ a perturbative approach to solve the dynamics. To begin, we expand the perturbed trajectory as
\begin{equation}
    x_\pm(t) \approx x_\pm^{(0)}(t) + x_\pm^{(1)}(t),
\end{equation}
where $x_\pm^{(0)}(t)$ denotes the ideal trajectories given in Eq.~\eqref{ideal trajectories}, which satisfy the unperturbed equation of motion~\eqref{ideal EOM}. Substituting this expansion into the noisy equation of motion~\eqref{EOM under noise} for quadratic noise (such as gravity-gradient noise)~\cite{PhysRevResearch.3.023178,Junca2019} yields the first-order dynamical equation
\begin{equation}
    \ddot{x}_\pm^{(1)} = \nu_0^2 x_\pm^{(1)} + \delta\nu^2(t)x_\pm^{(0)}.
\end{equation}
For simplicity, we impose the initial conditions $x_\pm^{(1)}(0)=0$ and $\dot{x}_\pm^{(1)}(0)=0$. Solving this inhomogeneous equation via the Green's function method yields
\begin{equation}
    x_\pm^{(1)}(t) = \frac{1}{\nu_0}\int_0^t \sinh\!\big[\nu_0(t-\tau)\big]\delta\nu^2(\tau)x_\pm^{(0)}(\tau)\,\mathrm{d}\tau,
\end{equation}
which takes the form of a convolution between the quadratic noise source and the retarded kernel, i.e., $x_\pm^{(1)}(t)=[\sinh(\nu_0 t)/\nu_0]\ast [\delta\nu^2(t)x_\pm^{(0)}(t)]$. The resulting velocity fluctuation is
\begin{equation}
    \dot{x}_\pm^{(1)}(t) = \int_0^t \cosh\!\big[\nu_0(t-\tau)\big]\delta\nu^2(\tau)x_\pm^{(0)}(\tau)\,\mathrm{d}\tau.
\end{equation}
Substituting the ideal trajectories Eq.~\eqref{ideal trajectories}, the first-order trajectory perturbation at the final time $2T$ is
\begin{equation}
    x_\pm^{(1)}(2T) = \frac{1}{\nu_0}\int_0^{2T} \sinh\!\big[\nu_0(2T-\tau)\big]x_\pm^{(0)}(\tau)\delta\nu^2(\tau)\,\mathrm{d}\tau.
\end{equation}

Notably, the two arms acquire opposite perturbations, so quadratic noise induces a Humpty-Dumpty problem~\cite{Englert1988} characterized by the contrast defined in Eq.~\eqref{contrast definition}. In particular, the differential position and momentum deviations at $t=2T$ are given by
\begin{equation}\label{quadratic deviations}
\begin{aligned}
    \Delta x(2T) &= \frac{1}{\nu_0}\int_0^{2T} \sinh\!\big[\nu_0(2T-\tau)\big]\\
    &\qquad\times\big[x_+^{(0)}(\tau)-x_-^{(0)}(\tau)\big]\delta\nu^2(\tau)\,\mathrm{d}\tau,\\
    \Delta p(2T) &= m\int_0^{2T} \cosh\!\big[\nu_0(2T-\tau)\big]\\
    &\qquad\times\big[x_+^{(0)}(\tau)-x_-^{(0)}(\tau)\big]\delta\nu^2(\tau)\,\mathrm{d}\tau.
\end{aligned}
\end{equation}
Therefore, the contrast defined in Eq.~\eqref{contrast definition} is
\begin{equation}
\begin{aligned}
    C(2T) &= \exp\bigg\{-\frac{1}{8\det\Sigma(2T)}\bigg[\sigma_P^2(2T)\Delta x^2(2T) \\ 
        +& \sigma_X^2(2T)\Delta p^2(2T) - 2\sigma_{XP}(2T)\Delta x(2T)\Delta p(2T)\bigg]\bigg\}.
\end{aligned}
\end{equation}
Since the two arms acquire opposite perturbations, $\Delta x(2T)$ and $\Delta p(2T)$ are generically nonzero, so $C(2T)<1$. Thus, quadratic curvature noise degrades the witness through the Humpty-Dumpty channel even when the ideal trajectories close exactly.

Since $\delta\nu^2(t)$ is Gaussian, the contrast in Eq.~\eqref{contrast definition} is a random variable; its ensemble average is the quantity that enters the witness in Eq.~\eqref{witness}. To leading order in the noise,
\begin{multline}
    \mathbb{E}[C]\simeq 1-\frac{1}{8\det\Sigma(2T)}\mathbb{E}\Big[\sigma_P^2(2T)\Delta x^2(2T)\\
    +\sigma_X^2(2T)\Delta p^2(2T)-2\sigma_{XP}(2T)\Delta x(2T)\Delta p(2T)\Big].
\end{multline}
The required noise averages are determined by $S_{\nu\nu}(\omega)$ through the Wiener-Khinchin theorem, as in Sec.~\ref{sec:path_dephasing}.

Before closing, we remark on a related claim in the literature. Reference~\cite{PhysRevD.107.104053} states that a single symmetric interferometer is insensitive to gravity-gradient noise because a harmonic perturbation imparts the same phase to both arms. That statement is correct for the differential path phase, which is the signal used there, but it does not imply that the spin witness is blind to gravity-gradient noise. As the differential deviations in Eq.~\eqref{quadratic deviations} and the contrast in Eq.~\eqref{contrast definition} show, the opposite arm perturbations reduce the contrast even when the phase difference vanishes. A symmetric single interferometer therefore retains a gravity-gradient sensitivity channel through the Humpty-Dumpty effect, although not through the phase. This channel is absent from phase-only sensitivity estimates such as those in Ref.~\cite{PhysRevD.107.104053}.

\section{Discussion and Conclusion}\label{sec:discussion}

Compared with harmonic-trap SGIs, where real-axis resonances at $\omega = \pm\omega_0$ yield linear-in-time dephasing $\sigma_\phi^2 \propto T S(\omega_0)$~\cite{9bzl-lfnq}, replacing $\omega_0 \to i\nu_0$ in an IHP rotates the transfer-function poles onto the imaginary axis at $\omega = \pm i\nu_0$ (alongside $\omega=0$)~\cite{Moorthy:2025bpz}. The dephasing variance therefore probes the analytically continued spectrum $S_{aa}(i\nu_0)$---corresponding to a $\cosh(\nu_0\tau)$-weighted integral of the noise autocorrelation when convergent---and grows exponentially via $\sinh(2\nu_0 T)$ due to the exponential arm separation $\Delta x(t)$. In addition, the covariance matrix $\Sigma(t)$ expands exponentially throughout $0 < t < 2T$, directly competing with hyperbolic trajectory deviations in the Humpty-Dumpty metric $\Sigma^{-1}(2T)$.

Across the three noise channels in the symmetric protocol ($x_+ = -x_-$), linear acceleration noise ($\delta a$) causes only dephasing and preserves unit contrast ($\delta x_+ = \delta x_-$), whereas magnetic-gradient noise ($\delta\eta$) and quadratic curvature noise ($\delta\nu^2$) cause zero dephasing ($F_\nu \equiv 0$) but degrade the contrast via arm-antisymmetric deviations. Consequently, even a single symmetric interferometer retains Humpty-Dumpty sensitivity to gravity-gradient fluctuations, unlike in phase-only estimates~\cite{PhysRevD.107.104053}. Extending our idealized one-dimensional impulse-reflection model to multi-stage anharmonic protocols~\cite{PhysRevA.111.052207,Rizaldy:2026cln}, rotational dynamics~\cite{Rizaldy:2026rot}, and collisional decoherence~\cite{PhysRevA.84.052121} will further clarify the trade-off between rapid spatial inflation and noise amplification in macroscopic quantum superposition experiments.

\appendix
% \onecolumngrid
\section{Gaussian Dynamics in a Driven Inverted Harmonic Potential}
\label{appendix a}

This appendix derives the propagator and Gaussian-state dynamics used in Sec.~\ref{sec:setup}. The derivation follows the path-integral treatment of harmonic and inverted harmonic potentials in Ref.~\cite{PhysRevA.111.052207}. Over an interval during which the spin-dependent force is constant, we write the Hamiltonian as
\begin{equation}
    \hat H_a=\frac{\hat p^2}{2m}-\frac{1}{2}m\nu_0^2\hat x^2+ma\hat x,
\end{equation}
where $a$ is a signed acceleration. For the two interferometer arms, $a_\pm=\pm g\mu_B\eta/m$ in the notation of Eq.~\eqref{pm Hamiltonian}; the corresponding momentum is reversed by the pulse at the switching time while $a_\pm$ remains unchanged. The corresponding Lagrangian is
\begin{equation}
    L_a(x,\dot{x})=\frac{m}{2}\dot{x}^2+\frac{m\nu_0^2}{2}x^2-ma x,
\end{equation}
and the classical equation of motion is
\begin{equation}
    \ddot{x}=\nu_0^2x-a.
\end{equation}

\subsection{Classical action and propagator}

Let $\tau=t_2-t_1>0$, $x_1=x(t_1)$, and $x_2=x(t_2)$. Introducing the shifted coordinate $y=x-a/\nu_0^2$ reduces the dynamics to that of an undriven inverted harmonic oscillator. The classical action can consequently be written as
\begin{equation}
\begin{aligned}
 S_a(x_2,t_2;x_1,t_1)
 =& \frac{m\nu_0}{2\sinh(\nu_0\tau)}\big[(x_2^2+x_1^2)\cosh(\nu_0\tau)\\
 &-2x_1x_2\big] \\
 &+\frac{ma\,[1-\cosh(\nu_0\tau)]}{\nu_0\sinh(\nu_0\tau)}(x_1+x_2) \\
 &+\frac{ma^2}{\nu_0^3}\tanh\!\left(\frac{\nu_0\tau}{2}\right)
 -\frac{ma^2\tau}{2\nu_0^2}.
\end{aligned}
\end{equation}
The last two terms are independent of the endpoints; they therefore contribute only a global phase to a single branch, but must be retained when phases from different force histories are compared.

Because the action is quadratic in the endpoints, the Van Vleck formula is exact. The propagator is
\begin{multline}
    K_a(x_2,t_2;x_1,t_1)=\\
    \sqrt{\frac{m\nu_0}{2\pi i\hbar\sinh(\nu_0\tau)}}
    \exp\!\left[\frac{i}{\hbar}S_a(x_2,t_2;x_1,t_1)\right].
\end{multline}
Thus, for an initial wave function $\psi(x,0)$,
\begin{equation}
    \psi(x,t)=\int_{-\infty}^{+\infty}K_a(x,t;x',0)\psi(x',0)\,\mathrm{d}x'.
\end{equation}
The Gaussian integral implied by this expression shows directly that a Gaussian initial state remains Gaussian under the driven inverted harmonic dynamics.

\subsection{Phase-space evolution}

For completeness, the same result can be expressed in phase space. Defining $\boldsymbol{r}=(x,p)^T$, the Heisenberg equations give the affine symplectic transformation
\begin{equation}
    \boldsymbol{r}(t)=M(t)\boldsymbol{r}(0)+\boldsymbol{d}_a(t),
\end{equation}
where
\begin{align}
    M(t)=
    \begin{pmatrix}
        \cosh(\nu_0t) & \sinh(\nu_0t)/(m\nu_0)\\
        m\nu_0\sinh(\nu_0t) & \cosh(\nu_0t)
    \end{pmatrix},
    \\
    \boldsymbol{d}_a(t)=
    \begin{pmatrix}
        a[1-\cosh(\nu_0t)]/\nu_0^2\\
        -ma\sinh(\nu_0t)/\nu_0
    \end{pmatrix}.
\end{align}
It follows that the first moments and covariance matrix of any Gaussian state evolve as
\begin{equation}
    \bar{\boldsymbol{r}}(t)=M(t)\bar{\boldsymbol{r}}(0)+\boldsymbol{d}_a(t),
    \qquad
    \Sigma(t)=M(t)\Sigma(0)M^T(t).
\end{equation}
In particular, for $\bar{x}(0)=\bar{p}(0)=0$ and $\sigma_{XP}(0)=0$, the displacement is
\begin{equation}
    \bar{x}(t)=\frac{a}{\nu_0^2}[1-\cosh(\nu_0t)],
    \qquad
    \bar{p}(t)=-\frac{ma}{\nu_0}\sinh(\nu_0t),
\end{equation}
which agrees with Eq.~\eqref{Evolution of Gaussian states} after setting $a=\pm g\mu_B\eta/m$. The covariance components in this case are
\begin{equation}
\begin{aligned}
    \sigma_X^2(t)={}&\sigma_X^2(0)\cosh^2(\nu_0t)
    +\frac{\sigma_P^2(0)}{m^2\nu_0^2}\sinh^2(\nu_0t),\\
    \sigma_P^2(t)={}&m^2\nu_0^2\sigma_X^2(0)\sinh^2(\nu_0t)
    +\sigma_P^2(0)\cosh^2(\nu_0t),\\
    \sigma_{XP}(t)={}&\frac{1}{2}\left(m\nu_0\sigma_X^2(0)
    +\frac{\sigma_P^2(0)}{m\nu_0}\right)\sinh(2\nu_0t).
\end{aligned}
\end{equation}
The force changes only the displacement vector; it does not affect $M(t)$ or the covariance matrix. This separation is what permits the two spin branches to share an identical wave-packet width while following different mean trajectories.

\section{Calculation Details on Residue Theorem}\label{appendix b}

This appendix details the residue-theorem evaluation of the PSD integrals appearing in Eq.~\eqref{linear response sigma}. For completeness, we also record the general quadratic-noise evaluation for unequal arm amplitudes; it vanishes identically for the symmetric protocol considered in the main text.

\subsection{Mathematical Properties of the PSD}

To apply the residue theorem, we first specify the analytic structure required of a PSD $S(\omega)$ upon continuation to the complex plane. In most physical situations, the PSD of a stationary stochastic noise process satisfies the following basic properties:
\begin{itemize}
    \item $S(\omega)$ is an even function, i.e. $S(-\omega)=S(\omega)$.
    \item $S(\omega)$ admits a meromorphic continuation away from the real axis and decays sufficiently rapidly on the large semicircle used below.
\end{itemize}
In many physically relevant situations, the PSD exhibits a low-frequency divergence, $S(\omega)\sim1/\omega^n$. We regularize it by introducing a small frequency cutoff $\epsilon$ below the experimental frequency resolution. For example,
\begin{equation}
    S(\omega) = \frac{1}{(\omega^2+\epsilon^2)^{n/2}}.
\end{equation}
For even $n$, this regularized model is meromorphic and reproduces $S(\omega)\sim1/\omega^n$ when $\omega\gg\epsilon$. More generally, the contour arguments below require a meromorphic continuation; branch cuts must be treated separately.

We next state the properties of the analytically continued PSD used in the calculation. In the following, $S$ denotes either $S_{aa}$ or $S_{\nu\nu}$, as appropriate.
\begin{lemma}\label{lemma 1}
At regular points on the imaginary axis, the analytically continued PSD is real: $S(i\nu)\in\mathbb{R}$.
\end{lemma}
\begin{proof}
Since $S(\omega)$ is even and real on the real axis, its Taylor series contains only even powers with real coefficients,
\begin{equation}
    S(\omega) = \sum\limits_{n=0}^\infty a_{2n}\omega^{2n},
\end{equation}
because odd-order terms would violate the even symmetry. Evaluating this series at a purely imaginary frequency $\omega=i\nu$ yields
\begin{equation}
    S(i\nu) = \sum\limits_{n=0}^\infty a_{2n}(-1)^n\nu^{2n},
\end{equation}
which is real.
\end{proof}
\begin{corollary}\label{corollary 1}
    The derivative of the PSD is purely imaginary along the imaginary axis: $\operatorname{Re}[S'(i\nu)]=0$.
\end{corollary}

\begin{lemma}\label{lemma 2}
The poles of $S(\omega)$ are symmetric with respect to both axes. Specifically, if $\omega_0$ is an $n$th-order pole of $S(\omega)$, then $-\omega_0$ and $\omega_0^*$ are also $n$th-order poles.
\end{lemma}
\begin{proof}
Without loss of generality, let $\omega_j$ be a $k$th-order pole in the first quadrant. Then $S(\omega)$ has the Laurent expansion
\begin{equation}
    S(\omega) = \frac{S_0}{(\omega-\omega_j)^k} + \cdots.
\end{equation}
Evenness gives a second Laurent expansion,
\begin{equation}
    S(\omega) = S(-\omega) = \frac{(-1)^kS_0}{(\omega+\omega_j)^k} + \cdots,
\end{equation}
so $-\omega_j$ is also a $k$th-order pole. Since $S$ is real on the real axis, Schwarz reflection gives $S(\omega^*)=[S(\omega)]^*$, and hence
\begin{equation}
    S(\omega) = [S(\omega^*)]^* = \frac{S_0^*}{(\omega-\omega_j^*)^k} + \cdots,
\end{equation}
so $\omega_j^*$ is also a $k$th-order pole. Combining the two symmetries shows that $-\omega_j^*$ is a pole as well.
\end{proof}
\begin{lemma}\label{lemma 3}
For a transfer function $F(\omega)$ satisfying $F(-\omega^*)=[F(\omega)]^*$, paired off-axis poles of $S(\omega)$ contribute only an imaginary part to the contour integral
\begin{equation}
    \int_{-\infty}^{\infty}F(\omega)S(\omega)\,\mathrm{d}\omega.
\end{equation}
In contrast, if $F(-\omega^*)=-[F(\omega)]^*$, the paired contribution is real.
\end{lemma}
\begin{proof}
Let $\omega_j$ be a pole of $S(\omega)$. By Lemma \ref{lemma 2}, $-\omega_j^*$ is a pole in the same half-plane. Their combined contour contribution is
\begin{equation}
    2\pi i\left(\mathop{\text{Res}}\limits_{\omega=\omega_j}[F(\omega)S(\omega)] + \mathop{\text{Res}}\limits_{\omega=-\omega_j^*}[F(\omega)S(\omega)]\right).
\end{equation}

If $F(-\omega^*)=[F(\omega)]^*$, then $F(-\omega^*)S(-\omega^*)=[F(\omega)S(\omega)]^*$, so
\begin{equation}
    \mathop{\text{Res}}\limits_{\omega=-\omega_j^*}[F(\omega)S(\omega)] = \mathop{\text{Res}}\limits_{\omega=-\omega_j^*}[F(-\omega^*)S(-\omega^*)]^*.
\end{equation}
By the change of variables $\omega=-z^*$, the residue at $-\omega_j^*$ on the left corresponds to the residue at $z=\omega_j$ on the right, which yields
\begin{equation}
    \mathop{\text{Res}}\limits_{\omega=-\omega_j^*}[F(\omega)S(\omega)] = \left[\mathop{\text{Res}}\limits_{\omega=\omega_j}[F(\omega)S(\omega)]\right]^*.
\end{equation}
Thus, the poles $\omega_j$ and $-\omega_j^*$ contribute
\begin{equation}
    4\pi i\text{Re}\left[\mathop{\text{Res}}\limits_{\omega=\omega_j}[F(\omega)S(\omega)]\right],
\end{equation}
which is purely imaginary.

Similarly, if $F(-\omega^*)=-[F(\omega)]^*$, the pair contributes
\begin{equation}
    -4\pi\text{Im}\left[\mathop{\text{Res}}\limits_{\omega=\omega_j}[F(\omega)S(\omega)]\right],
\end{equation}
which is real.
\end{proof}

\subsection{Linear noise}

We now evaluate the integrals, beginning with the dephasing induced by linear noise. The transfer function $F_a(\omega)$ in Eq.~\eqref{transfer functions} can be expanded as
\begin{equation}
\begin{split}
    F_a(\omega) =& \frac{4\nu_0^2(\Delta A)^2}{\omega^2(\omega^2+\nu_0^2)^2}\bigg(\nu_0^2\sin^2(\omega T) + \omega^2\sinh^2(\nu_0T) \\
        &- 2\nu_0\omega\sinh(\nu_0T)\sin(\omega T) \bigg).
\end{split}
\end{equation}
Accordingly, the dephasing variance in Eq.~\eqref{linear response sigma} separates into three contributions:
\begin{equation}
\begin{split}
    \sigma_a^2 =& \frac{4m^2\nu_0^2(\Delta A)^2}{2\pi\hbar^2} \bigg[\int_{-\infty}^{+\infty}\nu_0^2\frac{1-\cos(2\omega T)}{2\omega^2(\omega^2+\nu_0^2)^2}S_{aa}(\omega) \\
        &- 2\nu_0\sinh(\nu_0T)\frac{\omega\sin(\omega T)}{\omega^2(\omega^2+\nu_0^2)^2}S_{aa}(\omega) \\
        &+ \sinh^2(\nu_0T)\frac{\omega^2}{\omega^2(\omega^2+\nu_0^2)^2}S_{aa}(\omega)\,\mathrm{d}\omega \bigg].
\end{split}
\end{equation}
To apply the residue theorem, we observe that the first term is precisely the real part of
\begin{equation}
    I_1 = \nu_0^2\int_{-\infty}^{+\infty}\frac{1-\mathrm{e}^{2i\omega T}}{2\omega^2(\omega^2+\nu_0^2)^2}S_{aa}(\omega)\,\mathrm{d}\omega,
\end{equation}
and the second term corresponds to the imaginary part of
\begin{equation}
    I_2 = -2\nu_0\sinh(\nu_0T)\int_{-\infty}^{+\infty}\frac{\mathrm{e}^{i\omega T}}{\omega(\omega^2+\nu_0^2)^2}S_{aa}(\omega)\,\mathrm{d}\omega.
\end{equation}
The third term is
\begin{equation}
    I_3 = \sinh^2(\nu_0T)\int_{-\infty}^{+\infty}\frac{S_{aa}(\omega)}{(\omega^2+\nu_0^2)^2}\,\mathrm{d}\omega.
\end{equation}

All three integrals can be evaluated using a semicircular contour in the upper half-plane. Each integrand has a second-order pole at $\omega=i\nu_0$, as well as the poles of $S_{aa}(\omega)$. In addition, $\omega=0$ is a second-order pole of $I_1$ and a first-order pole of $I_2$. 

The transfer functions
\begin{equation}
\begin{aligned}
    F_1(\omega) &= \frac{1-\mathrm{e}^{2i\omega T}}{2\omega^2(\omega^2+\nu_0^2)^2}, \\
    F_2(\omega) &= \frac{\mathrm{e}^{i\omega T}}{\omega(\omega^2+\nu_0^2)^2}, \\
    F_3(\omega) &= \frac{1}{(\omega^2+\nu_0^2)^2},
\end{aligned}
\end{equation}
satisfy that 
\begin{equation}
\begin{aligned}
    F_1(-\omega^*) &= \left[F_1(\omega)\right]^*, \\
    F_2(-\omega^*) &= -\left[F_2(\omega)\right]^*, \\
    F_3(-\omega^*) &= \left[F_3(\omega)\right]^*.
\end{aligned}
\end{equation}

By Lemma \ref{lemma 3}, poles of $S_{aa}(\omega)$ contribute only to the components of $I_1$, $I_2$, and $I_3$ that do not enter the variance. Hence, $\sigma_a^2$ is determined by the poles at $\omega=i\nu_0$ and $\omega=0$.

For notational convenience, let $f_1(\omega)$, $f_2(\omega)$, and $f_3(\omega)$ denote the integrands of $I_1$, $I_2$, and $I_3$, respectively. The relevant residues are listed in Table~\ref{table 1}.
\begin{table*}
\centering
\caption{Residues associated with linear noise.}
\label{table 1}
\begin{tabular}{l|l}
\hline
    $2\pi i\,\mathop{\text{Res}}\limits_{\omega=i\nu_0} f_1(\omega)$
    &
    $\begin{aligned}
        \frac{\pi e^{-\nu_0 T}}{2\nu_0^3} &\left(\nu_0 T e^{-\nu_0 T} - 3\sinh(\nu_0 T)\right) S_{aa}(i\nu_0) + \frac{i\pi e^{-\nu_0 T}}{2\nu_0^2}\sinh(\nu_0 T) S_{aa}'(i\nu_0)
    \end{aligned}$
    \\
    $\pi i\,\mathop{\text{Res}}\limits_{\omega=0} f_1(\omega)$
    &
    $\frac{\pi T}{\nu_0^2} S_{aa}(0)$
    \\
    \hline

    $2\pi i\,\mathop{\text{Res}}\limits_{\omega=i\nu_0} f_2(\omega)$
    &
    $\begin{aligned}
        \frac{\pi e^{-\nu_0 T}}{\nu_0^3}\sinh(\nu_0 T) &\bigg(i(2+\nu_0 T) S_{aa}(i\nu_0) + \nu_0 S_{aa}'(i\nu_0)\bigg)
    \end{aligned}$
    \\
    $\pi i\,\mathop{\text{Res}}\limits_{\omega=0} f_2(\omega)$
    &
    $-\frac{2\pi i}{\nu_0^3}\sinh(\nu_0 T) S_{aa}(0)$
    \\
    \hline

    $2\pi i\,\mathop{\text{Res}}\limits_{\omega=i\nu_0} f_3(\omega)$
    &
    $\frac{\pi}{2\nu_0^3}\sinh^2(\nu_0 T)
    \left(S_{aa}(i\nu_0) - i\nu_0 S_{aa}'(i\nu_0)\right)$
    \\
\hline
\end{tabular}
\end{table*}

By Lemma~\ref{lemma 1}, $S_{aa}(i\nu_0)\in\mathbb{R}$, and by Corollary~\ref{corollary 1}, $S_{aa}'(i\nu_0)$ is purely imaginary. Thus, $2\pi i\mathop{\text{Res}}\limits_{\omega=i\nu_0}f_1(\omega)$ is real and $2\pi i\mathop{\text{Res}}\limits_{\omega=i\nu_0}f_2(\omega)$ is purely imaginary. Since the variance contains the real part of $I_1$, the imaginary part of $I_2$, and $I_3$, it becomes
\begin{equation}
\begin{aligned}
    \sigma_a^2 &= \frac{m^2T(\Delta A)^2}{\hbar^2}\left(S_{aa}(i\nu_0)+2S_{aa}(0)\right) \\
        &+ \frac{m^2\nu_0(\Delta A)^2}{2\hbar^2}\sinh(2\nu_0T)\frac{\mathrm{d}}{\mathrm{d}\omega}\left(\frac{S_{aa}(\omega)}{\omega}\right)\bigg|_{\omega=i\nu_0} \\
        &- \frac{4m^2(\Delta A)^2}{\hbar^2\nu_0}\sinh(\nu_0T)S_{aa}(0).
\end{aligned}
\end{equation}
Note that the derivative term can equivalently be expressed through the residue associated with $I_3$.

\subsection{Quadratic noise}

For completeness, we record the general quadratic-noise dephasing for unequal arm amplitudes. For general $A_\pm$, the transfer function introduced in Eq.~\eqref{transfer functions definition} reads
\begin{multline}
    F_\nu(\omega) = 4(\Delta A^2)^2\nu_0^2\bigg[\frac{6\nu_0^3\sin(\omega T)}{\omega(\omega^2+\nu_0^2)(\omega^2+4\nu_0^2)}\\
    - \frac{2\sinh(\nu_0T)}{\omega^2+\nu_0^2} + \frac{\sinh(2\nu_0T)}{\omega^2+4\nu_0^2}\bigg]^2,
\end{multline}
where $\Delta A^2\equiv A_+^2-A_-^2$. For the symmetric protocol $A_+=-A_-$, one has $\Delta A^2=0$ and hence $F_\nu(\omega)\equiv0$; all results in this subsection then vanish. The main text therefore uses only the linear-noise dephasing, while the quadratic noise enters through the contrast analyzed in Sec.~\ref{sec:quadratic}.

The transfer function can be expanded as
\begin{equation}
\begin{split}
    F_\nu(\omega) =& \frac{4\nu_0^2(\Delta A^2)^2\left(6\nu_0^3\sin(\omega T) + C_1\omega + C_2\omega^3\right)^2}{\omega^2(\omega^2+\nu_0^2)^2(\omega^2+4\nu_0^2)^2} \\
        =& \frac{4\nu_0^2(\Delta A^2)^2}{\omega^2(\omega^2+\nu_0^2)^2(\omega^2+4\nu_0^2)^2}\\
        &\times\bigg(18\nu_0^6(1-\cos(2\omega T)) \\
            &+ 12\nu_0^3(C_1\omega+C_2\omega^3)\sin(\omega T)\\
            &+ (C_1\omega+C_2\omega^3)^2\bigg),
\end{split}
\end{equation}
where 
\begin{equation}
\begin{aligned}
    C_1 &= \nu_0^2(\sinh(2\nu_0T) - 8\sinh(\nu_0T)), \\
    C_2 &= \sinh(2\nu_0T) - 2\sinh(\nu_0T).
\end{aligned}
\end{equation}
Accordingly, the dephasing variance in Eq.~\eqref{linear response sigma} again separates into three contributions:
\begin{equation}
\begin{split}
    \sigma_\nu^2 =& \frac{4m^2\nu_0^2(\Delta A^2)^2}{2\pi\hbar^2} \int_{-\infty}^{+\infty}\bigg[\\
        &18\nu_0^6\frac{1-\cos(2\omega T)}{\omega^2(\omega^2+\nu_0^2)^2(\omega^2+4\nu_0^2)^2} \\
        &+ 12\nu_0^3\frac{(C_1+C_2\omega^2)\sin(\omega T)}{\omega(\omega^2+\nu_0^2)^2(\omega^2+4\nu_0^2)^2} \\
        &+ \frac{(C_1+C_2\omega^2)^2}{(\omega^2+\nu_0^2)^2(\omega^2+4\nu_0^2)^2}\bigg]S_{\nu\nu}(\omega)\,\mathrm{d}\omega.
\end{split}
\end{equation}
Similarly, the first term corresponds to the real part of the integral
\begin{equation}
    I_1 = 72\nu_0^8\int_{-\infty}^{+\infty}\frac{1-\mathrm{e}^{2i\omega T}}{\omega^2(\omega^2+\nu_0^2)^2(\omega^2+4\nu_0^2)^2}S_{\nu\nu}(\omega)\,\mathrm{d}\omega,
\end{equation}
and the second term corresponds to the imaginary part of the integral
\begin{equation}
    I_2 = 48\nu_0^5\int_{-\infty}^{+\infty}\frac{(C_1+C_2\omega^2)\mathrm{e}^{i\omega T}}{\omega(\omega^2+\nu_0^2)^2(\omega^2+4\nu_0^2)^2}S_{\nu\nu}(\omega)\,\mathrm{d}\omega, 
\end{equation}
and the third term is
\begin{equation}
    I_3 = 4\nu_0^2\int_{-\infty}^{+\infty}\frac{(C_1+C_2\omega^2)^2}{(\omega^2+\nu_0^2)^2(\omega^2+4\nu_0^2)^2}S_{\nu\nu}(\omega)\,\mathrm{d}\omega,
\end{equation}
where we have absorbed the prefactor $4\nu_0^2$ into $I_1, I_2, I_3$ so that $\sigma_\nu^2 = \frac{m^2(\Delta A^2)^2}{2\pi\hbar^2}\left[\operatorname{Re}I_1 + \operatorname{Im}I_2 + I_3\right]$. All three integrals can be evaluated using a semicircular contour in the upper half-plane. Each integrand has second-order poles at $\omega=i\nu_0$ and $\omega=2i\nu_0$, as well as the poles of $S_{\nu\nu}(\omega)$. In addition, $\omega=0$ is a second-order pole of $I_1$ and a first-order pole of $I_2$. 

The same symmetry argument based on Lemma~\ref{lemma 3} shows that the relevant contribution is determined by the poles at $\omega=i\nu_0$, $\omega=2i\nu_0$, and $\omega=0$.

Again let $f_1(\omega)$, $f_2(\omega)$, and $f_3(\omega)$ denote the three integrands above (with $S\equiv S_{\nu\nu}$). The resulting residues are summarized in Table~\ref{table 2}.
\begin{table*}
\centering
\small
\caption{Residues associated with quadratic noise.}
\label{table 2}
\begin{tabular}{l|l}
\hline
    $2\pi i\,\mathop{\text{Res}}\limits_{\omega=i\nu_0} f_1(\omega)$ & 
    $\begin{aligned}
        8\pi\mathrm{e}^{-2\nu_0T}T S(i\nu_0) - \frac{40\pi}{3\nu_0}\mathrm{e}^{-\nu_0T}\sinh(\nu_0T)S(i\nu_0) + 8\pi i\mathrm{e}^{-\nu_0T}\sinh(\nu_0T)S'(i\nu_0)
    \end{aligned}$ \\
    $2\pi i\,\mathop{\text{Res}}\limits_{\omega=2i\nu_0} f_1(\omega)$ &
    $\begin{aligned}
        \frac{\pi}{2}\mathrm{e}^{-4\nu_0T}T S(2i\nu_0) - \frac{25\pi}{12\nu_0}\mathrm{e}^{-2\nu_0T}\sinh(2\nu_0T)S(2i\nu_0) + i\frac{\pi}{2}\mathrm{e}^{-2\nu_0T}\sinh(2\nu_0T)S'(2i\nu_0)
    \end{aligned}$ \\
    $\pi i\,\mathop{\text{Res}}\limits_{\omega=0} f_1(\omega)$ &
    $9\pi TS(0)$ \\
    \hline
    $2\pi i\,\mathop{\text{Res}}\limits_{\omega=i\nu_0} f_2(\omega)$ & 
    $\begin{aligned}
        16\pi i\mathrm{e}^{-\nu_0T}\sinh(\nu_0T)T S(i\nu_0) - i\frac{32\pi}{3\nu_0}\mathrm{e}^{-\nu_0T}\sinh(\nu_0T)\left(\cosh(\nu_0T)-2\right)S(i\nu_0) + 16\pi\mathrm{e}^{-\nu_0T}\sinh(\nu_0T)S'(i\nu_0)
    \end{aligned}$ \\
    $2\pi i\,\mathop{\text{Res}}\limits_{\omega=2i\nu_0} f_2(\omega)$ &
    $\begin{aligned}
        \pi i\mathrm{e}^{-2\nu_0T}\sinh(2\nu_0T)T S(2i\nu_0) + i\frac{2\pi}{3\nu_0}\mathrm{e}^{-2\nu_0T}\sinh(\nu_0T)\left(7\cosh(\nu_0T)+4\right)S(2i\nu_0) + \pi\mathrm{e}^{-2\nu_0T}\sinh(2\nu_0T)S'(2i\nu_0)
    \end{aligned}$ \\
    $\pi i\,\mathop{\text{Res}}\limits_{\omega=0} f_2(\omega)$ &
    $\frac{3\pi i}{\nu_0}\left(\sinh(2\nu_0T)-8\sinh(\nu_0T)\right)S(0)$ \\
    \hline
    $2\pi i\,\mathop{\text{Res}}\limits_{\omega=i\nu_0} f_3(\omega)$ & 
    $\begin{aligned}
        -\frac{8\pi}{3\nu_0}\sinh^2(\nu_0T)\left(4\cosh(\nu_0T)-3\right)S(i\nu_0) - 8\pi i\sinh^2(\nu_0T)S'(i\nu_0)
    \end{aligned}$ \\
    $2\pi i\,\mathop{\text{Res}}\limits_{\omega=2i\nu_0} f_3(\omega)$ &
    $\begin{aligned}
        \frac{\pi}{3\nu_0}\sinh^2(\nu_0T)\cosh(\nu_0T)\left(3\cosh(\nu_0T)+16\right) S(2i\nu_0) - 2\pi i\sinh^2(\nu_0T)\cosh^2(\nu_0T)S'(2i\nu_0)
    \end{aligned}$ \\
\hline
\end{tabular}
\end{table*}
Finally, the quadratic-noise variance is
\begin{equation}
\begin{split}
    \sigma_\nu^2 =& \frac{m^2T}{4\hbar^2}(\Delta A^2)^2\left(16S_{\nu\nu}(i\nu_0) + S_{\nu\nu}(2i\nu_0) + 18S_{\nu\nu}(0)\right) \\
        &+ \frac{3m^2}{2\hbar^2\nu_0}(\Delta A^2)^2\left(\sinh(2\nu_0T)-8\sinh(\nu_0T)\right) S_{\nu\nu}(0) \\
        &- \frac{4m^2}{3\hbar^2\nu_0}(\Delta A^2)^2\left(\sinh(3\nu_0T)+\sinh(\nu_0T)\right) S_{\nu\nu}(i\nu_0) \\
        &+ \frac{2m^2}{3\hbar^2\nu_0}(\Delta A^2)^2\left(\sinh(3\nu_0T)-\sinh(\nu_0T)\right) S_{\nu\nu}(2i\nu_0) \\
        &+ \frac{m^2\nu_0}{4\hbar^2}(\Delta A^2)^2\bigg[8\sinh(2\nu_0T)\frac{\mathrm{d}}{\mathrm{d}\omega}\left(\frac{S_{\nu\nu}(\omega)}{\omega}\right)\bigg|_{\omega=i\nu_0} \\ &+ \sinh(4\nu_0T)\frac{\mathrm{d}}{\mathrm{d}\omega}\left(\frac{S_{\nu\nu}(\omega)}{\omega}\right)\bigg|_{\omega=2i\nu_0}\bigg].
\end{split}
\end{equation}

\section*{Acknowledgements}
R. Zhou was supported by the National Natural Science Foundation of China (Grant No. 12605032).

\end{document}